\documentclass[11pt,a4paper]{article}
\usepackage[T1]{fontenc}
\usepackage{lmodern}
\usepackage[margin=27mm]{geometry}
\usepackage{amsmath,amssymb,amsthm}
\usepackage{booktabs}
\usepackage[hidelinks]{hyperref}
\usepackage[expansion=false,nopatch=footnote]{microtype}
\newtheorem{theorem}{Theorem}
\newtheorem{lemma}[theorem]{Lemma}
\newtheorem{proposition}[theorem]{Proposition}
\newtheorem{corollary}[theorem]{Corollary}
\theoremstyle{definition}
\newtheorem{definition}[theorem]{Definition}
\newcommand{\N}{\mathbb{N}}
\newcommand{\Z}{\mathbb{Z}}
\newcommand{\PQ}{\mathsf{PQ}}
\newcommand{\DQBF}{\mathsf{DQBF}}
\newcommand{\NP}{\mathsf{NP}}
\newcommand{\NEXP}{\mathsf{NEXPTIME}}
\newcommand{\SumRel}{\operatorname{Sum}}
\newcommand{\AND}{\mathbin{\wedge}}
\newcommand{\OR}{\mathbin{\vee}}
\newcommand{\SAT}{\operatorname{SAT}}
\newcommand{\AC}{\mathcal{AC}}
\newcommand{\bits}{\operatorname{bits}}

\usepackage{setspace}

\newif\ifreviewlayout

\ifreviewlayout
\else
\fi

\title{Prequadratic Diophantine Satisfiability\texorpdfstring{\\}{ }Is NEXPTIME-Complete}
\author{Domenico Cantone\\[2pt]\small Department of Mathematics and Computer Science\\\small University of Catania, Italy}
\date{22 December 2026}
\hypersetup{pdfauthor={Domenico Cantone},pdftitle={Prequadratic Diophantine Satisfiability Is NEXPTIME-Complete}}
\begin{document}
\maketitle
\begin{abstract}
A prequadratic Diophantine system consists of linear integer constraints together with inequalities of the form $x\leqslant yz$ over the nonnegative integers. In 1996, McAllester, Givan, Witty, and Kozen proved that the satisfiability problem for such systems is in NEXPTIME and conjectured that it is in NP. We prove that it is NEXPTIME-complete. The proof uses short prequadratic systems to force doubly exponential integers and thereby express exact multiplication on a large bounded domain. It then uses the Chinese remainder theorem to represent exponentially long Boolean tables and certify the position of each bit by arithmetic constraints, yielding a polynomial-time reduction from dependency quantified Boolean formulas. If each product atom is accompanied by an explicit binary bound on the difference of its factors, satisfiability is instead NP-complete. We also establish NEXPTIME-completeness for quantifier-free Boolean algebra with Presburger arithmetic extended by positive top-level constraints on direct images of Cartesian products under single-use total binary functions over finite nonempty universes. For XML specifications with absolute primary multi-attribute keys and unary foreign keys, consistency is NEXPTIME-complete even for nonrecursive document type definitions, document trees of depth at most one, and keys of arity at most two.
\end{abstract}

\begin{center}
\begin{minipage}{0.9\textwidth}
\end{minipage}
\end{center}


\section{Introduction and main result}\label{sec:intro}
In their 1996 LICS paper on Tarskian set constraints, McAllester, Givan, Witty, and Kozen~\cite[Section~3, p.~142]{lics96} introduced prequadratic Diophantine constraints, namely linear constraints and atoms $x\leqslant yz$ over the nonnegative integers. They proved a nondeterministic exponential-time upper bound for the satisfiability problem and conjectured that it belongs to NP. In 1998, Mielniczuk and Pacholski~\cite[p.~590]{mp} obtained a NEXPTIME upper bound for the nonrecursive Tarskian problem without reducing it to prequadratic Diophantine constraints, thus leaving the arithmetic conjecture open. Givan et al.\ restated the conjecture in the extended journal version of their paper in 2002~\cite[Section~4.5]{givan}. The same arithmetic problem arose in the study of consistency of XML specifications by Arenas, Fan, and Libkin~\cite{arenas}. Kobayashi and Ohsaki~\cite{ko} subsequently studied decidability of monotone Diophantine constraints via AC tree automata; our concern here is the exact complexity of the prequadratic fragment.

More recently, Raya, Hamza, and Kun\v{c}ak~\cite{raya} proved NP membership for linear arithmetic extended by $x\leqslant y^d$ and, separately, for the reverse inequalities. They explicitly left open NP membership for the extension by atoms $x\leqslant yz$~\cite[p.~22:2]{raya}. The question was also recalled in~\cite{cdmo}. To the best of our knowledge, the exact complexity of the general problem has remained open. We settle it by proving a matching NEXPTIME lower bound.

We write $\N=\{0,1,2,\ldots\}$ and denote the set of integers by $\Z$. All variables in numerical systems range over $\N$ and, except for any designated input parameters, are existentially quantified. We denote the complexity classes of decision problems solvable in nondeterministic polynomial time and nondeterministic exponential time by $\NP$ and $\NEXP$, respectively. The following definition fixes the normal form used throughout.
\begin{definition}\label{def:pq}
An instance of \emph{prequadratic Diophantine satisfiability}, denoted by $\PQ$, consists of a matrix $A\in\Z^{r\times n}$, a vector $b\in\Z^r$, and a set $T\subseteq\{1,\ldots,n\}^3$. The question is whether there exists a vector $x=(x_1,\ldots,x_n)\in\N^n$ satisfying $Ax\leqslant b$ (componentwise) and $x_i\leqslant x_jx_k$ for every $(i,j,k)\in T$.
\end{definition}
Integers and variable indices are encoded in binary. Linear inequalities may be encoded by listing their nonzero terms. For satisfiability, sparse and dense encodings are polynomially equivalent. Indeed, one may discard variables occurring neither in a nonzero matrix entry nor in a product triple, and renumber the remaining variables consecutively. One may also discard zero rows after checking $0\leqslant b_i$ for each such row $i$, returning a fixed inconsistent instance if any check fails. The remaining dimensions are bounded by the number of explicitly listed entries and indices, so conversion to dense form takes polynomial time. Deleted variables may be set to zero.

The problem $\PQ$ is called PDE in~\cite[Section~3.1]{arenas}. The variant allowing an arbitrary integral affine expression $L(x)$ on the left of a product is polynomially equivalent: replace $L(x)\leqslant yz$ by $L(x)\leqslant t$ and $t\leqslant yz$, with a fresh variable $t$. Any solution of the original inequality extends by setting $t=\max(0,L(x))$; conversely, the two new inequalities imply the original one. The definition in~\cite[Section~4.5]{givan} also allows a product of an arbitrary explicitly listed number of variables. For $r\geqslant3$, we replace $x\leqslant y_1\cdots y_r$ by the chain
\[
 x\leqslant y_1u_1,\quad u_j\leqslant y_{j+1}u_{j+1}\ (1\leqslant j\leqslant r-3),
 \quad u_{r-2}\leqslant y_{r-1}y_r,
\]
with fresh natural variables. By nonnegativity, successive substitution yields the original inequality; conversely, one may choose each $u_j=y_{j+1}\cdots y_r$. An affine left-hand side is first replaced by a fresh variable as above; products of zero or one factor give linear constraints. This binary normalization, used in~\cite{lics96}, introduces a number of atoms and variables linear in the number of listed factors. Equality of linear expressions is expressed by two inequalities. The following theorem settles the complexity of these equivalent formulations.

\begin{theorem}[Main theorem]\label{thm:main}
$\PQ$ is $\NEXP$-complete under polynomial-time many-one reductions.
\end{theorem}

The upper bound is the Prequadratic Decidability Theorem of~\cite[Section~4.5]{givan}. We recall its proof in Section~\ref{subsec:upper}, with explicit control of the size of the residual linear systems. The negative answer to the conjecture follows unconditionally from the hardness proof and the nondeterministic time hierarchy theorem.

The lower bound combines a prequadratic compilation with an arithmetic representation of Boolean tables. The central arithmetic step is to force a doubly exponential bound (Lemma~\ref{lem:force}) and use it to express exact multiplication on a bounded domain (Lemmas~\ref{lem:product}--\ref{lem:growth}). Sections~\ref{sec:modulus} and~\ref{sec:sum} then give a uniform arithmetic representation of Boolean tables. The construction certifies the modulus (Lemma~\ref{lem:modulus}), evaluates sums of local values (Lemma~\ref{lem:sum}), and certifies a bijection of positions (Proposition~\ref{prop:labels}).

The summation identity and the two tests for position labels are adapted from Ganz~\cite[Section~3.4(C)--(D), Lemma~3.13]{ganz}; we prove the needed facts directly and use, in place of that preprint's certification and fixed-arity machinery, polynomial-size Boolean and arithmetic circuits. Yu~\cite[Lemma~2.1]{yu} extracts binary words from modular idempotents in a different way. Both preprints seek a single polynomial independent of the word width; our construction allows the number of variables to grow polynomially in the logarithm of the width, with every nonlinear atom in the final system of the form $x\leqslant yz$.

The reduction in Section~\ref{sec:dqbf} relies on the classical NEXPTIME-completeness of dependency quantified Boolean formulas ($\DQBF$)~\cite[Theorem~5.2.1]{pra} and adapts the cofactor technique for succinct bit-vector logics~\cite{kfb,fkb,tocs}. Proposition~\ref{prop:equiv} establishes correctness of the arithmetic encoding; the uniform witness bound in Section~\ref{subsec:bounds} permits its compilation and completes the proof of Theorem~\ref{thm:main}.

Section~\ref{sec:boundary} establishes NP-completeness when each product has an explicit binary bound on the difference of its factors, and Section~\ref{sec:xml} derives consequences for XML consistency.

\paragraph{Further results.}
The appendices contain further results that are not needed for the proof of Theorem~\ref{thm:main}. Appendix~\ref{sec:bits} gives a prequadratic system of size polynomial in the bit length of a prescribed width, representing bitwise inclusion of two free words (Corollary~\ref{cor:inclusion}) and a projection-preserving translation of a fragment of succinct bit-vector circuits (Proposition~\ref{prop:bv}).

Appendix~\ref{app:set} establishes NEXPTIME-completeness when the linear part is specified by a single linear set with a base and generators in $\{0,1\}^d$ (Theorem~\ref{thm:generators}), and for quantifier-free Boolean algebra with Presburger arithmetic (QFBAPA) over finite nonempty universes extended by positive top-level direct-image constraints on binary Cartesian products under single-use total functions (Theorem~\ref{thm:images}).

Appendix~\ref{app:tableau} gives an alternative hardness reduction from computation tableaux using the same arithmetic infrastructure.

\paragraph{Relation to bounded Diophantine complexity.}
The 1976 question of Adleman and Manders~\cite{am}, whether $\mathsf{D}=\NP$, concerns fixed Diophantine equations with polynomially bounded witness lengths, whereas the 1996 conjecture concerns satisfiability with the system itself as input. Appendix~\ref{app:padding} gives alternative hardness arguments conditional, respectively, on the class equality and on the fixed-polynomial bitwise-inclusion claim in the December 2026 preprints. Both use our compilation lemma. The main proof, although it adapts techniques from those preprints, relies on neither of their claimed representation theorems.

\subsection{The upper bound}\label{subsec:upper}
We give a detailed account of the elimination argument of Givan et al.~\cite[Section~4.5]{givan}. We use the polynomial-time solvability of rational linear programming and the NP upper bound for integer linear feasibility~\cite{papadimitriou}.

\begin{proof}[Upper bound in Theorem~\ref{thm:main}]
Let $N$ be the binary input length and $n$ the number of variables after renumbering. We maintain a residual system of linear inequalities over nonnegative integers and product atoms not yet reduced to linear constraints. Substitution of a value for a factor makes its atom linear (also when that value is zero). If only the left-hand variable has been fixed, the residual atom may have a nonnegative constant on the left. The nonnegativity constraints are retained throughout.

At each stage we check rational feasibility of the linear part, rejecting if it is infeasible. If some remaining variable is bounded above on its rational solution polyhedron, we select one by linear programming, guess a nonnegative integer value for it within the computed bound, substitute that value, and collect the resulting linear inequalities. At most $n$ such substitutions are made. No such bound excludes the corresponding coordinate of a satisfying integer assignment, so a satisfiable input admits a branch that follows a solution through every substitution.

When the procedure stops, either all remaining variables are unbounded above or no variables remain. In the latter case we evaluate the residual constraints directly. Otherwise we test integer feasibility of the residual linear part, rejecting if it is infeasible. If the test succeeds, let $\beta$ be a nonnegative integer solution. Write the rational solution polyhedron of the residual linear system as $\{x\geqslant0\colon Ax\leqslant b\}$. For every unbounded coordinate there is a rational vector in its recession cone $\{d\geqslant0\colon Ad\leqslant0\}$ that is positive on that coordinate. Summing such directions and clearing denominators yields an integer vector $\alpha$ with all entries positive and $A\alpha\leqslant0$.

Hence $\beta+t\alpha$ satisfies the linear constraints for every $t\in\N$. In every remaining nonlinear atom the two factors are still unassigned variables. Their product grows quadratically with $t$, while the left-hand side is either constant or grows at most linearly. One common sufficiently large $t$ therefore satisfies all remaining product atoms. This proves soundness of the acceptance test.

For the time bound, let $B$ be the maximum bit length, including signs, of the entries and right-hand sides of the residual linear constraints and of the values already fixed. We may assume $B\geqslant2$. The rational polyhedron is pointed by nonnegativity. A finite coordinate maximum is attained at a vertex. In dimension at most $n$, Cramer's rule and the determinant bound give a numerator of absolute value at most $n!\,2^{nB}$ and a nonzero integral denominator. A guessed integer value therefore has at most $O(n(B+\log(n+1)))$ bits. Substituting it into a linear row involves a product of an old coefficient with the guessed value and an addition or subtraction. The coefficients or constants introduced by linearizing a product atom involve at most two fixed values. Thus, for an absolute constant $c$, the next maximum bit length is at most
\[
 c(n+1)\bigl(B+\log_2(n+1)+1\bigr).
\]
The number of constraints remains polynomial in $N$, as each product is linearized at most once. Since $n\leqslant N$ and initially $B=O(N)$, after at most $n$ substitutions all residual systems have total encoding length $2^{N^{O(1)}}$.

Linear programming, guessing the bounded values, and the final nondeterministic integer-feasibility test all take time polynomial in the encoding length of the corresponding residual system. This proves membership in $\NEXP$.
\end{proof}

\section{Doubly exponential constants}\label{sec:force}
Consider the sequence defined by $P_0=1$ and $P_{i+1}=P_i(P_i+1)$ for $i\geqslant0$. The numbers $P_i+1$ form Sylvester's sequence $2,3,7,43,1807,\ldots$~\cite{sylvester,oeis}. An Egyptian fraction identity for this sequence forces equality in a chain of prequadratic inequalities.

For an integer $h\geqslant1$, let $F_h$ denote the following system, in which $p_0,\ldots,p_h$, $q_0,\ldots,q_{h-1}$, $X$, $y_0,\ldots,y_{h-1},z$ are variables:
\begin{align}
 p_0&=1, & q_i&=p_i+1, & p_{i+1}&\leqslant p_iq_i &&(0\leqslant i<h),\label{eq:force1}\\
 X&\geqslant1, & X&\leqslant q_i y_i &&&&(0\leqslant i<h),\label{eq:force2}\\
 X&\leqslant p_hz, & \sum_{i=0}^{h-1}y_i+z&\leqslant X.\label{eq:force3}
\end{align}
All its constraints are prequadratic, and the number of variables and constraints is linear in $h$.

\begin{lemma}[Forcing lemma]\label{lem:force}
The system $F_h$ is satisfiable. Every solution satisfies $p_i=P_i$ for $0\leqslant i\leqslant h$ and $q_i=P_i+1$ for $0\leqslant i<h$. More precisely, the remaining variables are given by $X=jP_h$, $z=j$, and $y_i=jP_h/(P_i+1)$ for some positive integer $j$. Conversely, each such assignment is a solution.
\end{lemma}
\begin{proof}
By induction using~\eqref{eq:force1}, $p_i\leqslant P_i$ and $q_i\leqslant P_i+1$. The positivity of $X$ and~\eqref{eq:force2}--\eqref{eq:force3} imply that each $q_i$ and $p_h$ is positive. Dividing the inequalities by these numbers and summing gives
\[
 1\geqslant\sum_{i=0}^{h-1}\frac{1}{q_i}+\frac{1}{p_h}
 \geqslant\sum_{i=0}^{h-1}\frac{1}{P_i+1}+\frac{1}{P_h}=1.
\]
The last equality follows by telescoping $1/(P_i+1)=1/P_i-1/P_{i+1}$. Each reciprocal in the middle sum is at least its counterpart in the last, so equality forces $q_i=P_i+1$ and $p_h=P_h$, and hence $p_i=P_i$ for every $i$. Equality in the first estimate also forces $y_i=X/(P_i+1)$ and $z=X/P_h$. Since $X\geqslant1$ and $z$ is integral, $X=jP_h$ for an integer $j\geqslant1$. Conversely, the recurrence gives $P_h=\prod_{i=0}^{h-1}(P_i+1)$, so the indicated assignments are integral and satisfy all the constraints.
\end{proof}
Since $P_1=2$ and $P_{i+1}\geqslant P_i^2$, we have
\begin{equation}\label{eq:large}
 P_h\geqslant 2^{2^{h-1}}\qquad(h\geqslant1).
\end{equation}
Thus every solution of $F_h$, whose sparse encoding has length $O(h\log(h+1))$, has at least $2^{h-1}+1$ binary digits in the coordinate $p_h$. Prequadratic systems therefore lack a polynomial-bit model property. Although this excludes polynomial-length explicit solution witnesses, it does not by itself exclude membership in NP. To derive a complexity lower bound, we shall use the forced values to express further arithmetic operations.

\section{Exact multiplication on a bounded domain}\label{sec:exact}
Fix $h\geqslant1$ and take a copy of the forcing system $F_{h+1}$. Introduce the common parameters $B=p_h$ and $D_B$ with $D_B+B=p_{h+1}$. Lemma~\ref{lem:force} gives $B=P_h$ and $D_B=B^2$. The following construction uses this fixed square to force four auxiliary variables to attain their respective product bounds.

\begin{lemma}[Bounded exact multiplication]\label{lem:product}
With these common parameters, for $a,b\in\N$ with $a,b\leqslant B$, the graph of multiplication $c=ab$ is expressible by a prequadratic conjunction with a constant number of auxiliary variables and atoms.
\end{lemma}
\begin{proof}
Introduce $\bar a,\bar b$ with $a+\bar a=b+\bar b=B$ and four variables satisfying
\[
 u_{00}\leqslant ab,\quad u_{01}\leqslant a\bar b,\quad
 u_{10}\leqslant\bar a b,\quad u_{11}\leqslant\bar a\bar b.
\]
Impose $u_{00}+u_{01}+u_{10}+u_{11}=D_B$ and $c=u_{00}$. Since
\[
 ab+a\bar b+\bar a b+\bar a\bar b=B^2=D_B,
\]
the sum of the four upper bounds equals $D_B$. Each $u_{ij}$ must attain its upper bound, giving $c=ab$. Conversely, if $a,b\leqslant B$ and $c=ab$, choose the complements and take each $u_{ij}$ at its indicated upper bound. These choices satisfy the conjunction even when either factor is zero.
\end{proof}

A single copy of the forcing system suffices for all the products in an arithmetic conjunction.

\begin{lemma}[Compilation]\label{lem:compile}
Let $\mathcal{S}$ be a system of linear constraints over $\N$ and exact products $c=ab$, with binary encoding length $|\mathcal{S}|$. Given $h\geqslant1$ in unary, one can construct a prequadratic system of size polynomial in $|\mathcal{S}|+h$ which is satisfiable if and only if $\mathcal{S}$ has a solution in which all its variables are at most $P_h$. More precisely, the projection of the solution set of the prequadratic system onto the original variables is exactly the set of solutions of $\mathcal{S}$ bounded componentwise by $P_h$.
\end{lemma}
\begin{proof}
Introduce the common forcing system above and impose $x\leqslant B$ for every variable $x$ of $\mathcal{S}$. Replace every exact product by a fresh copy of the construction of Lemma~\ref{lem:product}, using the same parameters $B,D_B$. By Lemmas~\ref{lem:force} and~\ref{lem:product}, solutions of the resulting prequadratic system restrict to solutions of $\mathcal{S}$ bounded by $P_h$, and every such solution of $\mathcal{S}$ extends to the prequadratic system. The bounds $x\leqslant B$ apply to the variables of $\mathcal{S}$, including variables for intermediate arithmetic values; the auxiliary variables $u_{ij}$ may reach $B^2$, and the forcing system may reach $P_{h+1}$. The construction uses $O(h)$ additional atoms for the common parameters and a constant number for each product. Since $P_h$ is represented by the forcing constraints, the binary encoding has polynomial length.
\end{proof}

We use the following arithmetic abbreviations when constructing systems $\mathcal{S}$. For nonnegative expressions $a,b$ and a positive divisor $d$, write $a\equiv b\pmod d$ for the conjunction expressing divisibility of $a-b$ by $d$, namely $a+dr=b+ds$ with fresh $r,s\in\N$. Whenever the congruence holds, one of $r,s$ can be chosen zero and the other no larger than $|a-b|$. We denote the canonical residue of $a$ by $a\bmod d$, namely the unique $r$ satisfying $a\equiv r\pmod d$ and $0\leqslant r<d$. The quotient and remainder of $a$ by $d$ are expressed by $a=dq+r$ and $0\leqslant r<d$. We impose $d\geqslant1$ whenever positivity does not already follow from the constraints. Similarly, $M\mid P$, for $M\geqslant2$, abbreviates $P=MU$ for a fresh $U\in\N$.

An equality containing negative terms is rearranged, and strict inequalities over integers are replaced by non-strict inequalities with a unit offset. We introduce fresh variables for products and nonnegative subexpressions. A generated large constant used as a factor is likewise represented by a variable and an exact product. A power $a^e$ with a specified nonnegative exponent $e$ in binary is expressed by $O(1+\log(e+1))$ products via repeated squaring, with $a^0=1$. Thus all these abbreviations expand into linear constraints and exact products, to which Lemma~\ref{lem:compile} applies.

\subsection{A uniform bound on arithmetic evaluations}\label{subsec:growth}
Write $\bits(a)$ for the binary length of $a\in\N$, with $\bits(0)=1$. In a satisfying extension of an arithmetic system, some values may be chosen at the outset (for example by CRT). We call these values, together with the explicit literals, the \emph{seeds}. The remaining auxiliary values can often be obtained by a sequence of elementary arithmetic operations on the seeds.

\begin{lemma}[Arithmetic size estimate]\label{lem:growth}
If all seeds have at most $L$ bits and the remaining values are obtained by at most $t$ additions, multiplications, nonnegative differences, Euclidean quotients or remainders with positive divisors, every value has at most $2^t(L+2)$ bits. In particular, every value is at most $P_h$ for $h=t+\bits(L+2)+2$.
\end{lemma}
\begin{proof}
Each operation with operands of at most $b$ bits has an output of at most $2b+2$ bits. If $b_i$ is the maximum length so far, then $b_{i+1}+2\leqslant2(b_i+2)$. Iteration proves the estimate, and~\eqref{eq:large} gives the claimed bound by $P_h$.
\end{proof}

In our uses of the lemma, the reduction computes a syntactic upper bound on $t$ without evaluating the potentially enormous seeds. After expanding each specified power by repeated squaring, we count the elementary arithmetic operations needed to evaluate the expressions, adding a constant number for each modular or division constraint. In particular, if $a\equiv b\pmod d$ holds, a witnessing pair in $a+dr=b+ds$ can be obtained by taking the difference between the larger and smaller of $a,b$, dividing by $d$, and setting the appropriate coordinate to the quotient and the other to zero. The choice of coordinate affects the witness only; the symbolic constraints are unchanged. Copies and comparisons add no new large values, and all constraints on the seeds are retained.

Consequently, when the construction has polynomial size, $t$ has a polynomial upper bound computable from its syntax, and the compilation parameter $h$ is polynomial whenever $\bits(L)$ is polynomial. The lemma concerns only witness sizes; soundness of compilation follows independently from Lemma~\ref{lem:compile}.

\section{Certifying a CRT modulus and position labels}\label{sec:modulus}
Fix an integer $m\geqslant1$. We shall represent Boolean tables of width $W=2^m$ using an arithmetic modulus with $W$ prime factors. For this purpose, set
\begin{equation}\label{eq:parameters}
 \ell=2m+4,\qquad R=2^\ell,\qquad w=4R,\qquad k=w^2.
\end{equation}
The numbers in~\eqref{eq:parameters}, as well as $W$, have $O(m)$-bit descriptions. We construct large powers with these exponents by repeated squaring.

We first establish the existence of sufficiently many odd primes below $R$.

\begin{lemma}\label{lem:primes}
There exist at least $W$ distinct odd primes less than $R$.
\end{lemma}
\begin{proof}
Write $\pi(R)$ for the number of primes at most $R$. Since $R$ is even,
\[
 \frac{2^R}{R+1}\leqslant\binom{R}{R/2}\leqslant R^{\pi(R)}.
\]
The first bound holds because the central coefficient is the largest of the $R+1$ binomial coefficients. For the second, the formula for the exponent of a prime in a factorial bounds the exponent of each prime $p$ in $\binom{R}{R/2}$ by $\lfloor\log_pR\rfloor$: the contribution for each power of $p$ is 0 or 1. Taking logarithms gives
\[
 \pi(R)\geqslant\frac{R-\log_2(R+1)}{\ell}\geqslant\frac{R}{2\ell}\geqslant2W,
\]
where the last two inequalities follow from $R=2^{2m+4}$ and $m\geqslant1$. Indeed, $R\geqslant64$, $\log_2(R+1)\leqslant R/2$, and $2^{m+3}\geqslant2(2m+4)$. As $R$ is composite, omission of the prime 2 leaves at least $W$ odd primes strictly below $R$.
\end{proof}
This lemma guarantees the existence of witnesses without requiring the reduction to enumerate the primes.

\subsection{Local Boolean circuits}\label{subsec:localbool}
Introduce variables $M\geqslant2$ and $Q=M^{2k}$. We represent residue classes by their canonical representatives, the integers in $[0,Q)$. An idempotent is a residue $s$ satisfying $s^2\equiv s\pmod Q$. For a positive integer $a$, a prime $p$, and $d\geqslant1$, write $p^d\Vert a$ when $p^d$ divides $a$ and $p^{d+1}$ does not. For every prime power $p^d\Vert Q$, an idempotent has local residue 0 or 1 modulo $p^d$, since $p^d$ divides $s(s-1)$ and $s$ and $s-1$ are coprime. This holds without assuming that $M$ is squarefree. Conversely, by the Chinese remainder theorem (CRT), every choice of 0 or 1 in the prime-power components is realized by a unique idempotent.

For idempotents $a,b$, the Boolean gates AND and NOT are simulated by the canonical residues $c$ determined by
\[
 c\equiv ab\pmod Q,\qquad c+a\equiv1\pmod Q,
\]
respectively. The residues 0 and 1 represent constant Boolean tables. Induction on a Boolean circuit shows that the arithmetic evaluation reproduces its Boolean evaluation in every prime-power component simultaneously. The canonical output equals 1 precisely when the circuit accepts in every component. Each gate introduces a constant number of arithmetic constraints.

\subsection{Certification of the modulus}\label{subsec:primecert}
By the algorithm of Agrawal, Kayal, and Saxena~\cite{aks,akserr}, primality of a number represented by $\ell$ binary digits is decidable in deterministic polynomial time. Fix such a deterministic machine, allowing leading zeros and rejecting 0 and 1. We unroll its computation up to the polynomial time bound on $\ell$-bit inputs into a Boolean circuit on $\ell$ input wires. The resulting circuit, expressed using AND, NOT, and constants, has polynomial size and can be generated in polynomial time from $\ell$. The reduction constructs only the circuit description, not its evaluations on all possible inputs.

Take $\ell$ idempotents $b_0,\ldots,b_{\ell-1}$, with $b_0=1$. We evaluate the primality circuit using the local Boolean simulation and require its output to equal 1. Introduce a canonical residue $P$ with
\begin{equation}\label{eq:modcert}
 P\equiv\sum_{j=0}^{\ell-1}2^j b_j\pmod Q,\qquad M\mid P.
\end{equation}
Here the coefficients $2^j$ have only $O(\ell)$ bits. Both conditions expand into arithmetic constraints as in Section~\ref{sec:exact}.

The next lemma shows that these constraints force each prime factor of $M$ to occur with exponent one and to be represented by its own binary digits.

\begin{lemma}[Modulus certification]\label{lem:modulus}
Every solution of the preceding constraints has a nonempty set $\mathcal{P}$ of distinct odd primes less than $R$ such that
\begin{equation}\label{eq:validated}
 M=\prod_{p\in\mathcal{P}}p,\quad Q=M^{2k},\quad
 P\equiv p\pmod{p^{2k}}\quad(p\in\mathcal{P}).
\end{equation}
Conversely, any nonempty set $\mathcal{P}$ of distinct odd primes less than $R$ admits such a solution.
\end{lemma}
\begin{proof}
If $p^e\Vert M$ for a prime $p$ and $e\geqslant1$, then $p^{2ke}\Vert Q$. The local values of the $b_j$ constitute the binary digits of an odd prime $d_p<R$, by the circuit's acceptance and the constraint $b_0=1$. By~\eqref{eq:modcert}, $P\equiv d_p\pmod{p^{2ke}}$ and $p^e\mid P$, so $p^e\mid d_p$. Since $d_p$ is an odd prime, necessarily $p=d_p$ and $e=1$. As $d_p$ is odd and less than $R$, this proves~\eqref{eq:validated}.

Conversely, choose any such $\mathcal{P}$, form its product $M$ and set $Q=M^{2k}$. Use CRT to choose each input wire with the appropriate digit of $p$ in its $p^{2k}$ component, and evaluate the circuit. Its output is 1 in every component. The residue $P$ determined by~\eqref{eq:modcert} is congruent to $p$ modulo $p^{2k}$ in the corresponding component; hence $M\mid P$. This yields the required solution.
\end{proof}

For a certified modulus, we shall write $s(p)$ for the canonical residue of an integer $s$ modulo $p^{2k}$, for $p\in\mathcal{P}$. If $s$ is an idempotent, $s(p)$ is its local Boolean value.

\subsection{Candidate position labels}\label{subsec:labels}
In addition to the primality wires, we use $m$ idempotents $\lambda_0,\ldots,\lambda_{m-1}$, and write $K_j=2^{2^j}$ for the values of shared arithmetic circuits. Introduce a residue $E$ by
\begin{equation}\label{eq:labelE}
 E\equiv\prod_{j=0}^{m-1}\bigl(1+\lambda_j(K_j-1)\bigr)\pmod Q.
\end{equation}
Here $K_j-1$ is represented by a nonnegative variable whose sum with 1 is $K_j$. Let $i_p=\sum_{j=0}^{m-1}2^j\lambda_j(p)$. Then $0\leqslant i_p<W$, and
\begin{equation}\label{eq:labelslocal}
 E\equiv 2^{i_p}\pmod{p^{2k}}\qquad(p\in\mathcal{P}).
\end{equation}
A table of width $W$ requires precisely one prime for each index. At this stage the indices may repeat and their number need not equal $W$.

\section{CRT summation and exact certification of the labels}\label{sec:sum}
To recover numerical values from the prime-power components, we adapt the summation identity of~\cite[Section~3.4, Lemma~3.13]{ganz}. Choose a canonical residue $H$ such that
\begin{equation}\label{eq:H}
 2H\equiv P^w-1\pmod Q.
\end{equation}
Such an $H$ exists and is unique since $M$ is odd by Lemma~\ref{lem:modulus}. With the exponents fixed in~\eqref{eq:parameters}, define the relation $\SumRel(G,\tau)$, for a canonical residue $G$ and $\tau\in\N$, by the existential conjunction
\begin{align}
 C&\equiv GH^w\pmod Q, & 0&\leqslant C<Q,\label{eq:sum1}\\
 YP^k&\equiv CM^k\pmod Q, & 0&\leqslant Y<M^k,\label{eq:sum2}\\
 2^wY&\leqslant\tau M^k<2^wY+M^k,\label{eq:sum3}
\end{align}
with fresh variables $C,Y$ for each use of the relation. In particular,~\eqref{eq:sum3} expresses $\tau=\lceil 2^wY/M^k\rceil$, including when $Y=0$.

The summation relation recovers the sum of small local values from a single residue, as the following lemma shows.

\begin{lemma}[CRT summation]\label{lem:sum}
Suppose the modulus is certified as in Lemma~\ref{lem:modulus}, with parameters~\eqref{eq:parameters} and canonical residue $H$ satisfying~\eqref{eq:H}. Let $G$ be a canonical residue with $G\equiv g_p\pmod{p^{2k}}$, where $0\leqslant g_p\leqslant2^W$ are integers for all $p\in\mathcal{P}$. Then $\SumRel(G,\tau)$ holds if and only if $\tau=\sum_{p\in\mathcal{P}}g_p$.
\end{lemma}
\begin{proof}
For each $p\in\mathcal{P}$, the congruences~\eqref{eq:H} and~\eqref{eq:sum1} give $C\equiv c_p\pmod{p^{2k}}$, where
\[
 c_p=g_p\left(\frac{p^w-1}{2}\right)^w\in\N.
\]
Reducing~\eqref{eq:sum2} modulo $p^{2k}$ and using $P\equiv p\pmod{p^{2k}}$ yields $Yp^k\equiv c_pM^k\pmod{p^{2k}}$. Cancelling the common integer factor $p^k$ in this divisibility relation gives the equivalent congruence
\begin{equation}\label{eq:cancellation}
 Y\equiv c_p(M/p)^k\pmod{p^k}.
\end{equation}
Consequently,~\eqref{eq:sum2} determines the unique canonical representative modulo $M^k$ of the integer
\[
 Y_*:=\sum_{p\in\mathcal{P}}c_p(M/p)^k
     =\frac{M^k}{2^w}\sum_{p\in\mathcal{P}}g_p(1-p^{-w})^w.
\]
Indeed, every summand of $Y_*$ corresponding to a prime other than $p$ is divisible by $p^k$, whereas the summand at $p$ gives~\eqref{eq:cancellation}. The second expression uses $k=w^2$, and the first shows that $Y_*$ is a nonnegative integer. The number of primes in $\mathcal{P}$ is at most $R$, and hence $\sum_pg_p\leqslant R2^W<2^w$ by~\eqref{eq:parameters} and $W\leqslant R$. Hence $0\leqslant Y_*<M^k$, so $Y=Y_*$ is both necessary and sufficient for~\eqref{eq:sum2}.

By Bernoulli's inequality,
\[
 0\leqslant\sum_pg_p-\frac{2^wY}{M^k}
 \leqslant w\sum_pg_pp^{-w}\leqslant4R^2 2^{-3R}<1.
\]
The last estimates use $p\geqslant2$, $W\leqslant R$, and $w=4R$ (with $R\geqslant64$). Thus the ceiling in~\eqref{eq:sum3} equals the integer $\sum_pg_p$. Conversely, the indicated choices of $C,Y$ satisfy the congruences and yield precisely this ceiling.
\end{proof}

Alternatively, write $P=MU$. By~\eqref{eq:validated}, $M$ is squarefree and $p\Vert P$ for every $p\mid M$, so $\gcd(U,M)=1$. Since $Q=M^{2k}$, cancellation of the integer factor $M^k$ in~\eqref{eq:sum2} gives $YU^k\equiv C\pmod{M^k}$. Thus $Y$ is the unique representative in $[0,M^k)$ of $C(U^k)^{-1}$ modulo $M^k$. The inverse need not be expressed in the output system.

We now certify the labels by counting the primes and summing their associated powers of two. The binary carry argument below is adapted from Ganz~\cite[Section~3.4(D)]{ganz}.
\begin{proposition}[Bijection of positions]\label{prop:labels}
Augment the certification of Section~\ref{sec:modulus} by the two constraints
\begin{equation}\label{eq:count}
 \SumRel(1,W),\qquad \SumRel(E,2^W-1).
\end{equation}
Then in every solution $|\mathcal{P}|=W$ and $p\mapsto i_p$ is a bijection from $\mathcal{P}$ onto $\{0,\ldots,W-1\}$. Conversely, any choice of $W$ distinct odd primes below $R$ and any such bijection extends to a solution.
\end{proposition}
\begin{proof}
The local values $2^{i_p}$ of~\eqref{eq:labelslocal} lie in the range of Lemma~\ref{lem:sum}. Applying that lemma to~\eqref{eq:count} gives $|\mathcal{P}|=W$ and $\sum_p2^{i_p}=2^W-1$. A sum of $W$ powers of two has at most $W$ ones in its binary expansion, with strictly fewer if two summands coincide: replacing a repeated pair by the next power of two reduces the number of summands, and further such replacements eventually yield the binary expansion. Since $2^W-1$ has exactly $W$ ones, the $W$ indices must be distinct. Since they belong to a set of size $W$, every position occurs.

Conversely, use Lemma~\ref{lem:modulus} and choose the label idempotents by CRT from the digits of the desired indices. Lemma~\ref{lem:sum} then verifies both constraints of~\eqref{eq:count}. Existence of the required prime set is guaranteed by Lemma~\ref{lem:primes}.
\end{proof}

Once the labels are certified, the idempotents represent precisely the binary words of width $W$.

\begin{corollary}[Binary words]\label{cor:words}
For any common certified modulus and labeling satisfying Proposition~\ref{prop:labels}, the relation $\SumRel(sE\bmod Q,A)$, with $s$ idempotent, gives a bijection between the canonical idempotents modulo $Q$ and the integers $0\leqslant A<2^W$. In this correspondence, the local value of $s$ at the prime $p$ is precisely the bit of $A$ at position $i_p$. AND and NOT on the words of width $W$ are represented by multiplication and Boolean complement on the associated idempotents, respectively.
\end{corollary}
\begin{proof}
At $p^{2k}$ the residue $sE$ is congruent to $s(p)2^{i_p}$, where $s(p)\in\{0,1\}$. Lemma~\ref{lem:sum} gives $A=\sum_p s(p)2^{i_p}$. By Proposition~\ref{prop:labels}, these are exactly the binary digits of a unique integer in the indicated range; conversely, any such integer determines the local values, hence an idempotent by CRT. The claim about Boolean operations follows from the local gate rules of Section~\ref{subsec:localbool}.
\end{proof}

\paragraph{Example (four bits).}
Take $m=2$, so $W=4$ and $R=256$. Choose $M=3\cdot5\cdot7\cdot11$ and assign the labels as in the table below. Each column gives local values modulo $p^{2k}$. We write the most significant bit of a word first.
\[
\begin{array}{c|rrrr}
p&3&5&7&11\\ \hline
i_p&2&0&3&1\\
\lambda_1(p)&1&0&1&0\\
\lambda_0(p)&0&0&1&1\\
E(p)&4&1&8&2\\
s(p)&0&1&1&1\\
(sE)(p)&0&1&8&2
\end{array}
\]
The two sums in~\eqref{eq:count} give $4$ and $4+1+8+2=15$. The last row gives
$\SumRel(sE\bmod Q,11)$, so $s$ represents $(1011)_2$. The zero at prime $3$ clears bit $2$, according to its assigned label. Permuting the columns together leaves the word unchanged.

\section{Reduction from DQBF}\label{sec:dqbf}
\subsection{The source problem}
A dependency quantified Boolean formula has universal variables $u_0,\ldots,u_{m-1}$, existential variables $e_1,\ldots,e_q$ with specified dependency sets $D_a\subseteq\{0,\ldots,m-1\}$, and a propositional matrix $\varphi$. It is true when there exist Boolean functions $f_a\colon\{0,1\}^{D_a}\to\{0,1\}$ for $1\leqslant a\leqslant q$ such that for every assignment $\alpha\in\{0,1\}^m$ the formula $\varphi$ evaluates to true with $u_j=\alpha_j$ and $e_a=f_a(\alpha|_{D_a})$, where $\alpha|_{D_a}$ denotes the restriction to the coordinates in $D_a$. The functions $f_a$ are called Skolem functions. The decision problem $\DQBF$ of determining the truth of such formulas is NEXPTIME-complete~\cite{pra}. We may assume $m\geqslant1$ by adding, if necessary, a dummy universal variable belonging to no dependency set. All dependency sets are supplied explicitly.

\subsection{Encoding the Skolem functions}
We adapt the representation of Skolem-function cofactors by shifted bit tables used in the bit-vector reduction of~\cite{kfb,fkb,tocs}.

Use the common construction of Sections~\ref{sec:modulus}--\ref{sec:sum}, including both constraints~\eqref{eq:count}, for $W=2^m$. By Proposition~\ref{prop:labels}, the prime-power components correspond bijectively to the assignments of the $m$ universal variables, with $\lambda_j(p)$ equal to the $j$th bit of the assignment indexed by $i_p$. Introduce an idempotent $s_a$ for each $e_a$ and write $h_a(i)$ for its local Boolean value at the prime with label $i$. We next restrict these tables to functions of the prescribed variables.

For each $j\notin D_a$, choose the canonical Boolean complement $\bar\lambda_j$ with $\bar\lambda_j+\lambda_j\equiv1\pmod Q$. Introduce two canonical residues, $G^0_{a,j}$ and $G^1_{a,j}$, and their associated sums $A^0_{a,j},A^1_{a,j}$, as follows:
\begin{align}
 G^0_{a,j}&\equiv s_a\bar\lambda_j E\pmod Q, &
 \SumRel(G^0_{a,j},A^0_{a,j}),\nonumber\\
 G^1_{a,j}&\equiv s_a\lambda_j E\pmod Q, &
 \SumRel(G^1_{a,j},A^1_{a,j}).\label{eq:cofactors}
\end{align}
For $0\leqslant i<W$, let $i_j$ denote the $j$th binary digit of $i$, numbered from zero at the least significant digit. By Lemma~\ref{lem:sum},
\[
 A^b_{a,j}=\sum_{\substack{0\leqslant i<W\\i_j=b}}h_a(i)2^i\qquad(b=0,1).
\]
To make the table independent of this digit, impose
\begin{equation}\label{eq:cofactor}
 K_j A^0_{a,j}=A^1_{a,j}.
\end{equation}
The map $i\mapsto i+2^j$ is a bijection from the indices with $i_j=0$ to those with $i_j=1$, and leaves the other digits unchanged. In particular $i+2^j<W$ whenever $i_j=0$. Multiplication by $K_j=2^{2^j}$ shifts the bits at positions in the first set to their counterparts in the second; the distinct positions ensure that the shift is carry-free. Uniqueness of binary expansion shows that~\eqref{eq:cofactor} holds if and only if
\[
 h_a(i)=h_a(i+2^j)\qquad\text{for all }0\leqslant i<W\text{ with }i_j=0.
\]
Imposing this condition for every $j\notin D_a$ makes $h_a$ constant on each class of assignments agreeing on the digits in $D_a$, since any two such assignments are joined by changing one excluded digit at a time. Equivalently, $h_a$ is the extension to $\{0,1\}^m$ of a function on $\{0,1\}^{D_a}$. In particular, empty dependencies yield a constant function, whereas full dependencies require no equation~\eqref{eq:cofactor}.

We translate the propositional matrix into a circuit over AND, NOT, and constants (expressing OR by De Morgan's law), and evaluate it over the idempotents with inputs $\lambda_j$ and $s_a$. By the local gate rules of Section~\ref{subsec:localbool}, requiring output 1 ensures that $\varphi$ hold for every assignment with the corresponding local values of the existential variables.

\begin{proposition}\label{prop:equiv}
The arithmetic conjunction constructed from the DQBF instance is satisfiable if and only if that instance is true.
\end{proposition}
\begin{proof}
In any solution, the certified labels index all universal assignments. By~\eqref{eq:cofactor}, each table $h_a$ depends only on the variables in $D_a$ and so determines a valid Skolem function $f_a$. The circuit output 1 ensures that the matrix holds for every universal assignment with these functions.

Conversely, given valid Skolem functions, choose $W$ distinct odd primes below $R$ and a bijection to the positions. Proposition~\ref{prop:labels} provides the common arithmetic witnesses. Use CRT to choose each $s_a$ with the local value of the Skolem function at the corresponding assignment. The relations~\eqref{eq:cofactors} have witnesses by Lemma~\ref{lem:sum}, and independence of excluded variables gives~\eqref{eq:cofactor}. Evaluating the matrix yields 1 in every component and hence a canonical output of 1, as required.
\end{proof}

\subsection{Uniform size and witness bound}\label{subsec:bounds}
We now establish that the arithmetic system can be constructed in polynomial time and that suitable satisfying assignments are bounded by $P_h$, with $h$ polynomial in the instance size. Let $n$ denote the length of the DQBF instance. Both $m$ and $q$ are at most linear in $n$. The primality circuit has size polynomial in $\ell$; the remainder of the modulus and label construction uses a number of arithmetic operations polynomial in $m$. There are at most $qm$ pairs of cofactor sums and equations, and the matrix circuit has size polynomial in $n$. Every specified exponent in these constructions, including $2k,k,w,W,2^j$, has $O(m)$ bits. Repeated squaring therefore expresses each power by polynomially many exact products. The resulting expanded system $\mathcal{S}$ consists solely of linear constraints and exact products and can be generated in polynomial time.

We next bound the values of all variables of $\mathcal{S}$ in a satisfying assignment constructed from Skolem functions as in Proposition~\ref{prop:equiv}. We take as seeds $M$, $Q$, the canonical residues (including $P,H,E$, the primality and label wires, the Skolem-function idempotents, the gate outputs, and the residues $G^b_{a,j}$ and $C$ in the summation relations), the $Y$ and $\tau$ values for every summation, and the nonnegative magnitudes of explicit binary literals, including the small parameters. In the applications to words, we also include the chosen word values. Although $Q$ is taken as a seed for this estimate, its defining power and all its intermediate products are retained in $\mathcal{S}$.

The preceding existence proofs provide these seeds. All canonical residues are below $Q$, and
\begin{align*}
 \log_2 M&<R\ell,& \log_2Q&<2kR\ell=32R^3\ell,\\
 0\leqslant Y&<M^k,& 0\leqslant\tau&\leqslant R2^W.
\end{align*}
The binary word values are below $2^W$. In particular, the bit lengths of the seeds are at most
\[
 L_0=2^{4\ell+6},
\]
since $R=2^\ell$, $\ell\leqslant R$ and $W\leqslant R$. These seed values are needed only to prove the existence of a bounded solution for each true instance; constructing $\mathcal{S}$ does not require finding them.

We obtain the values of the remaining variables of $\mathcal{S}$ as follows.
\begin{itemize}
\item The intermediate variables for powers, products, sums and nonnegative differences (including $K_j-1$ and the powers of $M,P,H$) are values of the corresponding arithmetic expressions on the seeds. We expand all specified powers by repeated squaring before counting operations.
\item For each congruence $a\equiv b\pmod d$, we evaluate its expressions and choose witnesses in $a+dr=b+ds$ by a nonnegative difference and an exact quotient, as described in Section~\ref{subsec:growth}, setting the other coordinate to zero. The two products and, if introduced, the two sums are obtained by elementary arithmetic operations. Positivity of every divisor is ensured as in Section~\ref{sec:exact}. This covers the gate congruences, modulus and label equations, and both congruences in each summation relation.
\item For a division or canonical remainder not already chosen as a seed, we use the Euclidean quotient and remainder of the evaluated dividend by its positive divisor. For $M\mid P$ we choose $U=P/M$. The associated products and sums are again obtained by evaluating their expressions. Copies and tests of linear constraints need no additional large witnesses.
\end{itemize}
We evaluate the expressions in dependency order, introducing variables for their intermediate values. A sum of $r\geqslant1$ terms requires $r-1$ binary additions, with coefficient multiplications counted separately. A shared subexpression is counted once if its named value is reused. Unit offsets used to eliminate strict inequalities count as additions when variables are introduced for their values. Copies, input literals, and comparisons contribute no operations.

After expanding powers, let $t_{\mathrm{eval}}$ count the elementary expression evaluations, including non-seed remainders for congruences. If $c,d,v$ count congruences, Euclidean divisions and standalone divisibilities, respectively, we take $t=t_{\mathrm{eval}}+6c+4d+2v$. In addition to evaluating its operands, a congruence requires at most a difference, a quotient, two products and two sums; a division at most a quotient, a remainder, a product and a sum; divisibility at most a quotient and a product. For a seed constrained by a congruence, we count the operations for its defining relation in the same way, treating the seed itself as already available.

For the power expansions, the left-to-right square-and-multiply algorithm uses $\lfloor\log_2 e\rfloor+\operatorname{popcount}(e)-1$ products for $e>0$ (counting binary ones by $\operatorname{popcount}$), none for $e=0$.

For example, $2k=2^{2\ell+5}$, so forming $Q=M^{2k}$ requires $2\ell+5$ squarings. Once $P^k$ and $M^k$ are available, the congruence in~\eqref{eq:sum2} requires two products for its two sides and at most six further operations for its expansion, apart from the range test on $Y$. The shift factors can all be generated with $m-1$ products using $K_0=2$ and $K_{j+1}=K_j^2$.

The operation bound is therefore polynomial and computable from the syntax of the system, independently of the witness choices.

Lemma~\ref{lem:growth}, with $L=L_0$, gives $h=t+4\ell+9$, since $\bits(L_0+2)=4\ell+7$. Consequently, every variable of $\mathcal{S}$, including those introduced for intermediate values, is at most $P_h$ in the constructed assignment. The bound is not imposed on the additional internal variables of the prequadratic compilation itself (see Lemma~\ref{lem:compile}). By that lemma, every true DQBF instance gives rise to a satisfiable prequadratic system, and every solution of the prequadratic system restricts to a solution of $\mathcal{S}$. Neither the seed values nor $P_h$ need to be written in the binary description of the output system.

\begin{proof}[Lower bound in Theorem~\ref{thm:main}]
Proposition~\ref{prop:equiv} together with the uniform size and bound argument gives a polynomial-time many-one reduction from $\DQBF$ to $\PQ$. The NEXPTIME-hardness of DQBF, together with the upper bound in Section~\ref{subsec:upper}, establishes the theorem.
\end{proof}
The nondeterministic time hierarchy theorem gives the negative answer to the conjecture.

\begin{corollary}\label{cor:np}
The conjecture that prequadratic Diophantine satisfiability belongs to NP is false.
\end{corollary}
\begin{proof}
Otherwise, Theorem~\ref{thm:main} and closure of NP under polynomial-time many-one reductions would give $\NEXP\subseteq\NP$, contradicting the nondeterministic time hierarchy theorem.
\end{proof}

The size of binary coefficients is immaterial to the lower bound: their contributions can be expressed using short sequences of additions.

\begin{corollary}\label{cor:unit}
$\PQ$ remains $\NEXP$-complete when all entries of $A$ and $b$ belong to $\{-1,0,1\}$.
\end{corollary}
\begin{proof}
Move negative terms across each inequality. Use a shared variable constrained to equal $1$ for constant contributions. To compute $ax$ for $a>0$, start at $x$ and read the binary digits of $a$ after its leading one. Double the current value at each step and add $x$ when the digit is one, naming each output by a fresh variable. Omit zero terms and apply the same construction to constants using the shared unit. In every linear row, including those introduced by this evaluation, whenever a variable occurs twice on one side, replace each additional occurrence by a fresh copy constrained to equal the original. Thus even a doubling uses only unit coefficients. Replace equations by pairs of inequalities. Each assignment extends by taking the prescribed intermediate values; conversely, every extension computes the required multiples. The number of operations is linear in the total bit length of the coefficients and constants. Product atoms are unchanged, so Theorem~\ref{thm:main} applies.
\end{proof}

\section{Bounds on differences of the factors}\label{sec:boundary}
Theorem~5.1 of~\cite{raya} treats powers of a single variable. The following result allows the two factors to vary separately, subject to an explicit bound on their difference.

\begin{theorem}\label{thm:distance}
Suppose every product atom $x_i\leqslant y_i z_i$ is accompanied by $|z_i-y_i|\leqslant K_i$, where the $K_i$ are nonnegative integers given in binary. Satisfiability is NP-complete, and every satisfiable instance has a solution of polynomial bit length.
\end{theorem}
\begin{proof}
We guess signed integers $d_i$ with $|d_i|\leqslant K_i$. Retaining the linear part, we replace each guarded atom by
\[
 z_i=y_i+d_i,\qquad x_i-d_i y_i\leqslant t_i,\qquad t_i\leqslant y_i^2
\]
with fresh $t_i\in\N$. The $d_i$ are coefficients in the resulting system. Given a solution of the original system, take $d_i=z_i-y_i$ and $t_i=\max(0,x_i-d_i y_i)$. Conversely, the displayed constraints imply $x_i\leqslant y_i(y_i+d_i)$. The guessed coefficients have polynomial total bit length. The small-model bound proved in~\cite[Section~5]{raya} applies to each resulting system, so a successful branch yields a polynomial-bit solution of the original instance by projection. Linear integer feasibility alone gives NP-hardness.
\end{proof}

For example, the inequalities $p_{i+1}\leqslant p_iq_i$ in~\eqref{eq:force1} have a difference of one between their factors. The other products in $F_h$ are essential to the argument. Indeed, if $h\geqslant2$, then $q_0=2$ and $y_0=X/2\geqslant P_h/2$, so an explicit bound on their difference would itself require exponentially many bits as $h$ grows.

Table~\ref{tab:classes} compares the main theorem with the restriction just proved and with the generator restriction in Appendix~\ref{app:set}. The bound $K$ may vary from atom to atom and is given in binary. In the generator case a single linear set, specified by a base and generators with entries in $\{0,1\}$, replaces the linear inequalities.

\begin{table}[htbp]
\centering
\caption{Satisfiability over $\N$. Except in the generator case, linear integer constraints are always allowed. The first two rows treat the two directions separately, with integer exponents $d\geqslant2$.}\label{tab:classes}
\small
\renewcommand{\arraystretch}{1.2}
\begin{tabular*}{\linewidth}{@{\extracolsep{\fill}}lll@{}}
\toprule
Atoms and restrictions & Complexity & Reference\\
\midrule
$x\leqslant y^d$ & NP-complete & \cite[Thm.~5.1]{raya}\\
$y^d\leqslant x$ & NP-complete & \cite[Thm.~4.1]{raya}\\
$x\leqslant yz$, $|y-z|\leqslant K$ & NP-complete & Theorem~\ref{thm:distance}\\
$x\leqslant yz$ & NEXPTIME-complete & Theorem~\ref{thm:main}\\
$x\leqslant yz$, explicit $0$--$1$ generators & NEXPTIME-complete & Theorem~\ref{thm:generators}\\
Both $x\leqslant y^2$ and $y^2\leqslant x$ & Undecidable & \cite[Cor.~2.4]{raya}\\
\bottomrule
\end{tabular*}
\end{table}

For the first two rows, NP-hardness already follows from linear integer feasibility.

\section{Applications to consistency of XML specifications}\label{sec:xml}
Arenas, Fan, and Libkin~\cite{arenas} studied absolute key and foreign-key constraints on XML trees conforming to a document type definition (DTD). An absolute key for an element type requires distinct elements of that type to have different tuples of values for the indicated attributes; a unary foreign key requires each source attribute value to occur among the values of a designated target unary key. A set of constraints is primary if at most one key is defined for each element type, including keys required by foreign-key constraints. In the disjoint-key variant, any two distinct keys for the same type have disjoint attribute sets. We adopt their notation $\SAT(\AC^{*,1}_{K,FK})$ for the consistency problem with absolute multi-attribute keys and unary foreign keys, with $PK$ in place of $K$ when keys are primary. We also adopt their semantics: the indicated attributes are mandatory, trees are finite, and the domain of attribute values is unbounded. Our results concern absolute constraints in this DTD formalism, rather than relative keys or the different semantics of XML Schema.

The reductions of Arenas, Fan, and Libkin identify the two consistency problems with the arithmetic problem considered here.

\begin{corollary}\label{cor:xml}
The consistency problem $\SAT(\AC^{*,1}_{PK,FK})$ and the restriction of $\SAT(\AC^{*,1}_{K,FK})$ to disjoint constraints are both NEXPTIME-complete.
\end{corollary}
\begin{proof}
Theorem~3.1 and Corollary~3.6 of~\cite{arenas} establish the polynomial equivalence of these two problems to PDE, the problem of Definition~\ref{def:pq}. The result follows from Theorem~\ref{thm:main}.
\end{proof}

The following result imposes stronger restrictions on the DTD and on the arity of keys, using a shallow variant of the cardinality encoding in~\cite{arenas}.
\begin{theorem}\label{thm:shallow}
Consistency is NEXPTIME-complete even for nonrecursive DTDs admitting only document trees of depth at most two, with primary absolute keys of arity at most two and unary absolute foreign keys. The root is at depth zero.
\end{theorem}
\begin{proof}
Membership follows from Corollary~\ref{cor:xml}, since the restricted instances belong to the primary class. For hardness, we reduce $\PQ$. We first apply the normalization in the proof of Corollary~\ref{cor:unit}. Moving negative terms to the other side writes each linear inequality in the form
\begin{equation}\label{eq:xmllinear}
 \sum_i a_i x_i+c\leqslant\sum_i b_i x_i+d,
 \qquad a_i,b_i,c,d\in\N,
\end{equation}
with coefficients and constants in $\{0,1\}$. The multiplicities in the following productions can thus be written explicitly in polynomial space and time.

Let $x_1,\ldots,x_v$ be the variables of the normalized system. For each variable $x_i$, introduce an element type $X_i$ equipped with a mandatory attribute $\mathtt{@id}$ and a unary absolute key on that attribute. The notation $\mathtt{@id}$ denotes an ordinary attribute subject to its type's key, rather than a document-wide identifier. The root has a production consisting of $X_1^*\cdots X_v^*$ followed by the required constant contributions described below; the star denotes arbitrary finite repetition. For an element type $X$, write $|X|$ for the number of elements of that type in a document. Thus $|X_i|$ represents the value of $x_i$.

For each linear inequality $t$ of the form~\eqref{eq:xmllinear}, introduce leaf types $L_t,R_t$, each with a unary key on a mandatory $\mathtt{@id}$ attribute. The production for type $X_i$ contains exactly $a_i$ copies of $L_t$ and $b_i$ copies of $R_t$, using the coefficients of inequality $t$. The root also contains exactly $c$ copies of $L_t$ and $d$ copies of $R_t$. The indicated occurrences are concatenated in a fixed order. Impose the unary foreign key from $L_t.\mathtt{@id}$ to $R_t.\mathtt{@id}$. Distinctness of the source and target key values forces $|L_t|\leqslant |R_t|$, which is precisely the condition~\eqref{eq:xmllinear} for the counts of the $X_i$ elements. Conversely, whenever that inequality holds, the source keys can be assigned injectively to the target keys, including for zero counts.

For each product atom $t$ of the form $x_i\leqslant x_jx_k$, introduce a leaf type $U_t$ with two mandatory attributes $\mathtt{@a}$ and $\mathtt{@b}$ and a primary binary key on the pair of those attributes. Require one occurrence of $U_t$ in the production of $X_i$, so that $|U_t|=|X_i|$. Impose the two unary foreign keys from $U_t.\mathtt{@a}$ to $X_j.\mathtt{@id}$ and from $U_t.\mathtt{@b}$ to $X_k.\mathtt{@id}$. The key tuples of $U_t$ must then be distinct members of the Cartesian product of the target key sets, enforcing $|X_i|\leqslant|X_j||X_k|$. Conversely, if the inequality holds, one can choose the required number of distinct pairs, also when the target types coincide or their counts are zero.

The production for $X_i$ concatenates all its required leaf occurrences; every leaf type has empty production. The only possible type edges go from the root to an $X_i$ or a leaf, or from an $X_i$ to a leaf. Therefore the DTD is acyclic and every tree has depth at most two. The explicit multiplicities are polynomial by normalization. Every type has at most one key, with the largest arity being two; the target keys required by foreign keys coincide with the corresponding unary keys already prescribed.

In a satisfying document, the numbers $|X_i|$ satisfy every constraint of the normalized prequadratic system by the preceding argument. Conversely, a satisfying numerical assignment prescribes all the document multiplicities. We choose distinct unary key values within each type, assigning the $L_t$ values to distinct values used by the $R_t$ elements. For each $U_t$, we choose the pairs from the two designated sets of $X$-values. These choices do not conflict between different inequalities or product atoms, because they use fresh types and there are no other restrictions on attribute values. Thus a conforming document satisfying all constraints exists. This yields a polynomial-time reduction, and Theorem~\ref{thm:main} completes the hardness proof.
\end{proof}

The same populations can be obtained in documents of depth one by repeating fixed blocks of element types at the root.

\begin{corollary}\label{cor:flat}
With the same restrictions on keys and foreign keys, consistency remains $\NEXP$-complete for nonrecursive DTDs admitting only trees of depth at most one. The root production may be restricted to a concatenation of starred fixed words followed by a fixed word.
\end{corollary}
\begin{proof}
In the proof of Theorem~\ref{thm:shallow}, let $\alpha_i$ be the fixed word of leaf types in the production of $X_i$ and let $\beta$ be the fixed word of constant contributions at the root. Replace the root production by
\[
 (X_1\alpha_1)^*\cdots(X_v\alpha_v)^*\,\beta
\]
and give every other type the empty production. Each repetition of block $i$ contributes one $X_i$ and exactly the leaves formerly generated by that occurrence. Conversely, parsing the root word into blocks allows one to place each $\alpha_i$ back under its $X_i$. Both transformations preserve every type population and all attribute values. Absolute keys and foreign keys therefore have identical truth values. The transformation has linear cost in the production lengths, and membership follows from Corollary~\ref{cor:xml}.
\end{proof}

\section{Conclusions}
The NEXPTIME-completeness of prequadratic satisfiability settles the 1996 conjecture in the negative, independently of the hypothesis $\mathsf{D}=\NP$. The main lower bound rests on the compilation of bounded exact multiplication into prequadratic constraints and on a certified CRT representation. The forcing construction shows how short systems can require exponentially many bits in a coordinate; the CRT representation makes those bits accessible to the reduction.

Together with the NP upper bound for constraints $x\leqslant y^2$ over linear arithmetic~\cite{raya}, the result identifies a change in complexity when the two factors may vary independently, even with unit coefficients. Theorem~\ref{thm:distance} shows that allowing distinct factors still gives NP-completeness when their differences have explicit binary bounds. Appendices~\ref{sec:bits} and~\ref{app:set} extend these results to succinct word operations, linear sets with zero--one generators, and direct images of Cartesian products.

In the XML application of Section~\ref{sec:xml}, the two depth bounds give rise to different forms of repetition. At depth two the construction uses stars only on individual element types, whereas at depth one it repeats fixed blocks. Our constructions leave open the combined restriction to depth one and repetition of single types.

\appendix
\section{Succinct bitwise inclusion and bit-vector circuits}\label{sec:bits}
Write $a\preceq b$ if each set bit of $a$ is set in $b$. We use the idempotent test of Yu~\cite[Section~4]{yu} and Ganz~\cite[Section~3.4(D)]{ganz}. We formulate the test with the two input integers as free variables.

\begin{corollary}\label{cor:inclusion}
Given a positive width $N$ in binary, one can construct in time polynomial in $\bits(N)$ a prequadratic system whose projection onto $(a,b)$ is exactly
\[
 \{(a,b)\in\N^2\colon a,b<2^N,\ a\preceq b\}.
\]
\end{corollary}
\begin{proof}
Take $m=\max(1,\lceil\log_2 N\rceil)$ and $W=2^m$. We represent $a,b$ by idempotents $s_a,s_b$ as in Corollary~\ref{cor:words}, impose $a,b<2^N$, and require $s_a s_b\equiv s_a\pmod Q$. In each component the last condition excludes precisely the pair $(1,0)$. The upper bits beyond position $N-1$ vanish. Conversely, for any admissible pair we choose a certified labeling and the two corresponding idempotents. The seed estimates of Section~\ref{subsec:bounds} hold uniformly for every such pair, including $N=1$. The additional power $2^N$ requires $O(\bits(N))$ products. With the updated syntactic bound on $t$, Lemma~\ref{lem:growth} gives the same choice of $h$ simultaneously for every admissible pair. The restriction and extension statements in the proof of Lemma~\ref{lem:compile} preserve the projection.
\end{proof}

The following fragment has a NEXPTIME-hard satisfiability problem by Fr\"ohlich, Kov\'asznai, and Biere~\cite[Theorem~1]{fkb}, since their formulas can be read as circuits.

\begin{proposition}[Succinct bit-vector circuits]\label{prop:bv}
Consider well-typed acyclic circuits over unsigned words of positive binary-encoded widths, with binary constants, bitwise Boolean operations, equality returning one bit, and logical left shifts by nonnegative binary constants. Binary bitwise operations and equality take operands of the same width; bitwise operations and shifts preserve the operand width. There is a polynomial-time translation into prequadratic systems whose solutions project precisely onto the input assignments making a designated one-bit output equal to $1$.
\end{proposition}
\begin{proof}
Use a common certified width $W=2^m$, where $m=\max(1,\lceil\log_2 N_{\max}\rceil)$ and $N_{\max}$ is the largest wire width. Represent each width-$N$ wire by a word $u<2^N$ and its idempotent as in Corollary~\ref{cor:words}. This pads the word with zeros on the left. We fix the values of constant wires by linear equalities, using their residues modulo $2^N$ if the syntax admits constants exceeding the declared width. This needs only truncation to the low $N$ bits when the explicit binary description is longer than $N$; otherwise the constant is unchanged.

For AND we multiply the two idempotents modulo $Q$. For NOT we require the output to equal $2^N-1-u$, so that padding bits stay zero. These two gates suffice for the usual bitwise Boolean operations. For a left shift by $j<N$, take $(2^j u)\bmod 2^N$. If $j\geqslant N$, set the output to zero. To compare two width-$N$ words, form their bitwise exclusive OR $d$ and require the one-bit result $e$ to satisfy
\[
 1-e\leqslant d\leqslant (2^N-1)(1-e).
\]
If $d=0$ the lower bound forces $e=1$, and otherwise the upper bound forces $e=0$. This also handles equality outputs used as inputs to later gates.

Set the designated output to one. Induction on the gates in topological order shows that every solution evaluates the circuit correctly. Conversely, for any accepting input, evaluate the wires and use a common labeling to represent all their values. Each wire is below $2^W$ and hence fits the seed estimate of Section~\ref{subsec:bounds}. Each power requires $O(m+1)$ products by repeated squaring. Counting the common certification and the operations for each gate, including auxiliary gates, gives a polynomial upper bound $t$ independent of the assignment. Lemmas~\ref{lem:growth} and~\ref{lem:compile}, with $h=t+4\ell+9$, preserve all accepting assignments under projection.
\end{proof}

\section{Linear sets with binary generators and direct images of Cartesian products}\label{app:set}
\subsection{An explicit linear set}
Following~\cite[Section~6]{raya}, consider an input consisting of a base vector $a\in\N^d$, generators $b_1,\ldots,b_k\in\N^d$, and product atoms on coordinates of $v$. The problem is to determine whether some $v=a+\sum_j n_j b_j$, with $n_j\in\N$, satisfies the atoms.

\begin{theorem}\label{thm:generators}
This problem is NEXPTIME-complete even for a single linear set with all entries of the base and generators in $\{0,1\}$.
\end{theorem}
\begin{proof}
The parameterization is expressed by a system of linear equations, so membership follows from Theorem~\ref{thm:main}. For hardness, we use the restricted problem of Corollary~\ref{cor:unit}. We use the original unknowns as the parameters $n_j$. The coordinates initially consist of their projections and a constant coordinate $u=1$. We write each linear row as $L\leqslant R$ by moving negative terms to the other side. Both sides are sums of distinct parameters with constant term zero or one. We add coordinates for $L,R$ and impose $L\leqslant Ru$. The original product atoms are retained on the projection coordinates. The constant terms of these affine forms give the base and the coefficient columns give the generators. This polynomial-size description enforces precisely the original constraints for every parameter tuple.
\end{proof}

\subsection{Direct images of Cartesian products}\label{sec:images}
Yessenov, Piskac, and Kun\v{c}ak~\cite[Section~3.2]{yessenov} relate images of Cartesian products in a richer extension of QFBAPA to prequadratic inequalities, via an exponential-size reduction. Raya et al.~\cite[Section~7]{raya} study direct images of Cartesian powers under a restriction on function-symbol occurrences; their introduction also observes the cardinality condition for products of different sets. Under the single-use restriction, we obtain a polynomial-size reduction for products of two possibly different sets, including the empty-set cases.

Over a finite nonempty universe $U$, we consider a quantifier-free Boolean algebra formula with Presburger arithmetic (QFBAPA), as in~\cite[Figure~1]{raya}, conjoined with atoms
\[
 A_i=f_i[B_i\times C_i],
\]
where the sets are subsets of $U$. Each $f_i\colon U^2\to U$ is a total function occurring only in this atom. Set variables may occur in several atoms. The image atoms occur positively as top-level conjuncts.

\begin{theorem}\label{thm:images}
Satisfiability in this language is NEXPTIME-complete. Hardness holds even with nonempty sets in every image atom and only a conjunction of linear cardinality constraints in the QFBAPA part.
\end{theorem}
\begin{proof}
For fixed sets, an image atom is realizable precisely when either the domain Cartesian product and $A_i$ are both empty, or
\[
 1\leqslant |A_i|\leqslant |B_i||C_i|.
\]
In the latter case, we choose a surjection from the product onto the indicated image set. In either case we extend the partial map arbitrarily to $U^2$. Distinct function symbols make these choices independent.

For hardness, we represent each numerical variable $x$ by $|X|$. For each $x\leqslant yz$, we take fresh sets $A,B,C$ of cardinalities $x+y+z+1,y+1,z+1$, respectively, specified by linear equalities, and require $A=f[B\times C]$. The equivalence follows from
\[
 x+y+z+1\leqslant (y+1)(z+1)\quad\Longleftrightarrow\quad x\leqslant yz.
\]
All prescribed sizes can be realized simultaneously in a sufficiently large finite universe, since no intersections are prescribed. Conversely, the cardinalities in any model solve the original system.

For membership, we replace set inclusions by zero cardinalities of differences and set equalities by mutual inclusion. Let $r$ be the length of the list of all set terms whose sizes are needed, including $U$ and the operands of the image atoms. Each membership pattern on the set variables gives a vector in $\{0,1\}^r$ by evaluating the terms on one element. The vector of sizes is a nonnegative integer combination of such vectors. By the integer-cone bound recalled in~\cite[Theorem~2.7]{raya}, all listed sizes can be preserved using at most $2r\log_2(4r)$ distinct patterns. Conversely, any multiplicities give a realization by taking that many distinct elements of each pattern, provided $|U|\geqslant1$.

We guess polynomially many patterns, introduce natural variables for their multiplicities, and express each size as the corresponding linear sum. We also guess truth values satisfying the Boolean structure and impose the corresponding literals. Signed integer variables are represented by differences of naturals, and each disequality is handled by choosing one of the two strict orders. For divisibility by a positive constant, we use Euclidean division with a signed quotient and remainder between zero and the divisor minus one, testing the remainder for zero or positivity. Divisibility by zero, if allowed, is equality to zero. For each image we choose the empty case (guess which factor is empty) or the positive case above. Each branch gives a polynomial-size prequadratic system. Theorem~\ref{thm:main} supplies a nondeterministic exponential-time decision procedure for each branch.
\end{proof}

Under the single-use restriction, the passage from Cartesian squares to Cartesian products of possibly different sets thus raises the complexity from NP-completeness~\cite[Section~7]{raya} to NEXPTIME-completeness.

\section{Alternative proof by computation tableaux}\label{app:tableau}
For an alternative proof of NEXPTIME-hardness, we encode computation tableaux (see also Ganz~\cite[Section~3.5]{ganz}) using the binary-word representation of Corollary~\ref{cor:words}. This proof does not rely on the complexity classification of DQBF, but shares the CRT representation and compilation lemmas with the main proof. Every word of width $W$ can be specified by a variable $A\in[0,2^W)$ and its representation $\SumRel(sE\bmod Q,A)$ with fresh idempotent $s$. We write $A\AND B$ and $A\OR B$ for the bitwise conjunction and disjunction of words of width $W$. Their bitwise conjunction and complement are simulated by the corresponding congruences on the idempotents, and disjunction follows by De Morgan's law. For a specified $j$ with $0\leqslant j\leqslant W$, logical left and right shifts by $j$ are given by the remainder of $2^j A$ modulo $2^W$ and by the quotient of $A$ by $2^j$, respectively. The shift amounts have polynomial-length binary descriptions in the construction below. The required powers and Euclidean divisions are expressed as in Section~\ref{sec:exact}. All words share the same modulus and labeling.

Fix $L\in\NEXP$ and a nondeterministic one-tape machine for $L$ with a time bound $T=2^{p(n)}$ on inputs of length $n$, for a fixed integer-valued polynomial $p$. Standard simulation of a multitape machine by one tape changes the bound only by a polynomial in $T$, and hence preserves its exponential form. We use a semi-infinite tape with a left-end marker, with head initially on the marker and the input in the subsequent cells. The blank and the left-end marker are distinct and neither belongs to the input alphabet. We normalize the machine so that it cannot move left across the marker and so that accepting and rejecting states are absorbing, with stationary transitions for every tape symbol preserving the scanned symbol. Missing transitions are redirected to rejection. The time bound is now on reaching an accepting or rejecting state, and can be maintained by increasing $p$. We choose $p$ so that $T\geqslant n+2$.

Put $S=2^{p(n)+3}$ and $W=S^2$. The tableau has $S$ rows and $S$ columns. The outer two columns are walls, and the $S-2$ interior cells suffice for the whole computation, since the head can travel at most $T$ cells before halting. There are $S-1$ transitions between rows, so any accepting computation can be padded using the absorbing transition. The width $W$ is a power of two of the required form with $m=2(p(n)+3)$.

Let $\Gamma$ be a fixed finite alphabet of tableau symbols. It contains a wall symbol, denoted by $\mathrm{wall}$, ordinary tape symbols, and a symbol for each triple consisting of a state, a scanned tape symbol, and a valid transition chosen for that state and symbol. Such a triple is called a head symbol. The nondeterministic choice is included in the head symbol to ensure consistency of overlapping local tests. For every $a\in\Gamma$, let $X_a$ be a word of width $W$ whose bit at position $rS+i$ indicates the presence of symbol $a$ at row $r$, column $i$, numbered from zero. Require $X_a\AND X_b=0$ whenever $a\ne b$ and $\sum_{a\in\Gamma}X_a=2^W-1$. The disjointness makes the sum carry-free; consequently each cell has exactly one symbol.

The boundary columns and the first and last rows are selected by the masks
\begin{align*}
 J_{\mathrm{L}}&=(2^W-1)/(2^S-1), & J_{\mathrm{R}}&=2^{S-1}J_{\mathrm{L}},\\
 J_0&=2^S-1, & J_f&=2^{W-S}J_0.
\end{align*}
The quotient defining $J_{\mathrm{L}}$ is exact since $W=S^2$; its bits occur at all multiples of $S$. Thus $J_{\mathrm{L}},J_{\mathrm{R}}$ select the left and right wall columns, respectively, and $J_0,J_f$ select the initial and final row. Require $X_{\mathrm{wall}}=J_{\mathrm{L}}+J_{\mathrm{R}}$, thereby fixing the walls throughout the tableau. Let $I$ be the bitwise complement, in width $W$, of $J_{\mathrm{L}}\OR J_{\mathrm{R}}\OR J_f$. It selects precisely the interior cells outside the last row. Each mask is represented by polynomially many arithmetic operations on constants generated via repeated squaring.

The first row is specified as follows. Its column one has the head in the initial state, reading the left-end marker and carrying any applicable transition; the OR of the masks of these allowed head symbols, intersected with $J_0$, is $2^1$. For each ordinary input symbol, its incidence mask in $J_0$ is the specified sum of powers of two at its input positions $2,\ldots,n+1$. The remaining interior positions, except for the initial head, carry blanks, using the complement of the input, head and wall positions within $J_0$. All remaining ordinary symbols other than the blank have zero mask in that row. The initial head symbol already incorporates the marker and the disjointness of the masks precludes every other head. The construction also covers the empty input. Computing the initial masks uses polynomially many arithmetic operations in the input length.

Let $\mathcal{R}\subseteq\Gamma^4$ be the finite relation of admissible triples of neighboring current-row symbols and the corresponding next-row center symbol. The center must be an interior symbol. No update is allowed for triples containing more than one head. If the center is a head, its recorded choice fixes the next state, written symbol and movement. For a stationary move, the next center is the head with the prescribed next state and written symbol, carrying an arbitrary valid next transition; for a nonstationary move it is the ordinary written symbol. A move from the head into an adjacent wall is forbidden at this center. If the center is an ordinary tape symbol and the head of a neighbor moves into it, the next center is a head symbol with the prescribed next state, the tape symbol of the center, and an arbitrary valid next choice. In all other cases an ordinary center remains unchanged. The relation depends only on the fixed machine.

In a row with exactly one head, all allowed next rows therefore implement precisely its recorded transition and preserve exactly one head: the old head is updated, the destination (if different) is updated to the new head, and other ordinary symbols stay unchanged. The rule at the old head forbids moves into walls.

For every forbidden quadruple $(a,b,c,d)\notin\mathcal{R}$, require
\begin{equation}\label{eq:tableau}
 I\AND\bigl((2X_a)\bmod 2^W\bigr)\AND X_b
 \AND\left\lfloor X_c/2\right\rfloor
 \AND\left\lfloor X_d/2^S\right\rfloor=0.
\end{equation}
At any selected position $z=rS+i$, with $0\leqslant r\leqslant S-2$ and $1\leqslant i\leqslant S-2$, the five factors test membership in $I$ and the bits of $X_a,X_b,X_c,X_d$ at positions $z-1,z,z+1,z+S$, respectively. These positions are within the tableau. The mask $I$ excludes the boundary and last-row positions, so no horizontal or vertical wrap-around is tested. Thus~\eqref{eq:tableau} for all forbidden quadruples enforces exactly the local transition relation at every required center. Finally, we require the AND of $J_f$ with the OR of all accepting head-symbol masks to be nonzero, expressing this condition by a linear lower bound of 1 on the resulting word.

A satisfying assignment determines by the disjointness and covering conditions on the symbol words a well-defined tableau. Its first row is the initial configuration with one nondeterministic choice, and induction on the rows, using the local relation, shows that each consecutive row is a legal successor configuration with one head. The final row is accepting, so the original input belongs to $L$. Conversely, an accepting run padded to $S$ rows gives the prescribed masks and satisfies every local constraint, and Corollary~\ref{cor:words} supplies their common arithmetic representations.

The number of symbol words and forbidden quadruples is fixed for the chosen machine; the remaining masks and constraints use polynomially many operations on the input. All specified exponents, including $W,W-S,S,S-1$, and the initial positions, have polynomial-length binary descriptions. Thus the symbolic arithmetic construction has polynomial size and is generated in polynomial time. For a true instance, the chosen binary words are less than $2^W$, and its CRT seeds satisfy exactly the bounds of Section~\ref{subsec:bounds}. Lemma~\ref{lem:growth} therefore gives the same sufficient $h=t+4\ell+9$ for compilation by Lemma~\ref{lem:compile}, where $t$ bounds the number of elementary operations of the construction. This gives a polynomial-time many-one reduction from each $L\in\NEXP$ to $\PQ$, giving the alternative proof of hardness.

\section{Conditional shortcuts to the lower bound}\label{app:padding}
Neither argument below is used in Theorem~\ref{thm:main}. Each is conditional on a claim made in the preprints by Yu and Ganz: either the bounded class equality or the fixed-polynomial inclusion theorem would suffice, together with our compilation lemma, to derive the same hardness result. We do not assume that either hypothesis has been established.

\subsection{Exponential padding under the Adleman--Manders hypothesis}
Suppose $\mathsf{D}=\NP$. In the bounded definition of $\mathsf{D}$, every $H\in\NP$ over binary integers then has a fixed integer polynomial $F(z,w_1,\dots,w_s)$ and a polynomial $q\in\N[X]$ such that
\[
 z\in H\quad\Longleftrightarrow\quad
 \exists w\in\N^s\quad F(z,w)=0,\quad
 \sum_{i=1}^{s}\bits(w_i)\leqslant q(\bits(z)).
\]
Here $\bits(0)=1$, as in Section~\ref{subsec:growth}. We use the natural-witness formulation of the class equality. If a signed-witness representation is used instead, one may encode each witness by its sign and magnitude and retain the original length budget on the signed witnesses; the additional signs require only a fixed number of bits. See Yu~\cite[Corollary~1.2]{yu} and Ganz~\cite[Theorem~1.1]{ganz} for the claimed equality.

Fix $L\in\NEXP$ and choose a polynomial $r$ with nonnegative integer coefficients such that $M=2^{r(n)}>n+1$ bounds its nondeterministic running time on inputs of length $n$. Encode $x$ by $z=2^M+2^n+\operatorname{val}_2(x)$ (the empty string has value zero). The padded language belongs to $\NP$: recover $x$ by removing the marker at the second highest set bit (reject if it is absent), check the top bit index $M=2^{r(n)}$, and simulate for at most $M$ steps. We apply the assumed representation to this language, generate $2^M$ in $r(n)$ squarings, and express $F(z,w)=0$ by exact arithmetic.

We compute $D=q(M+1)$ in binary. To ensure soundness even if negative instances have larger roots, we enforce the witness budget: if $D<s$, we output a fixed contradiction; otherwise, we choose positive $b_i$ with $\sum_i b_i\leqslant D$ and require $w_i<2^{b_i}$. With $d=\bits(D)$, we write $b_i=\sum_{j<d}2^j e_{ij}$ for Boolean $e_{ij}$, and express
\[
 2^{b_i}=\prod_{j<d}\bigl(1+e_{ij}(2^{2^j}-1)\bigr).
\]
The powers $2^{2^j}$ are generated by consecutive squarings. The resulting conjunction has polynomial size. On a positive input, the seeds, including a bounded witness, have length at most $M+2D+2n+C+10$, where a fixed $C$ bounds the coefficient lengths of $F$. This bound has polynomial binary length. Lemmas~\ref{lem:growth} and~\ref{lem:compile} give a polynomial-size prequadratic system, and the original witness budget guarantees soundness.

\subsection{Using a fixed verifier for bitwise inclusion}
Suppose there is a fixed integer polynomial $G(a,b,\mathbf{w})$ whose zeros characterize inclusion $a\preceq b$ over integer witnesses, with a witness of polynomial total bit length in $W$ whenever the inclusion holds for width-$W$ words. This is the claim of Yu~\cite[Theorem~1.1]{yu} and Ganz~\cite[Theorem~3.3]{ganz}, including the absence of roots of any length on false inclusions.

We retain the tableau tests of Appendix~\ref{app:tableau}, but use words directly with $0\leqslant a,b,c,d\leqslant U=2^W-1$. We express $c=a\AND b$ by
\[
 c\preceq a,\qquad c\preceq b,\qquad a=c+d,\qquad d\preceq U-b.
\]
The first inclusion makes the subtraction $d=a-c$ borrow-free, and the last excludes from $d$ all set bits of $b$. Thus $c$ represents exactly the bitwise intersection. Complement is subtraction from $U$, and OR and shifts are obtained as before. We substitute a fresh copy of $G=0$ for every inclusion, splitting signed witnesses into differences of naturals. Soundness follows from the hypothesis on false inclusions. In a true instance, the word and witness seed lengths are bounded by $W+q(W)+C+2$, for some fixed polynomial $q$ and coefficient-length bound $C$. Its binary length and the operation count are polynomial in the unpadded input length. Lemmas~\ref{lem:growth} and~\ref{lem:compile} again yield the required reduction without CRT certification.

\begin{samepage}
\section*{Use of generative AI}
During the development and preparation of this work, the author used ChatGPT (OpenAI) as a supporting tool for mathematical exploration, critical discussion of proof arguments, bibliographic searches, and refinement of the exposition. The author directed the research, evaluated the suggestions provided by the tool, and assumes full responsibility for the mathematical results, proofs, and bibliographic accuracy of the manuscript.
\end{samepage}

\end{document}